\documentclass[aps,physrev,onecolumn,preprintnumbers,longbibliography,10pt]{revtex4-2}
\usepackage[colorlinks=true, linkcolor=blue, citecolor=blue, urlcolor=blue]{hyperref}
\usepackage{bm,latexsym,amssymb,amsmath,mathrsfs,mathtools,physics}
\usepackage{graphicx}
\usepackage{color}

\begin{document}

\title{HAL QCD method as a quantum-classical hybrid algorithm for nuclear scattering}

\author{Arata Yamamoto}

\affiliation{Center for Interdisciplinary Theoretical and Mathematical Sciences (iTHEMS), RIKEN, Saitama 351-0198, Japan}

\preprint{RIKEN-iTHEMS-Report-26}

\begin{abstract}
Scattering problems are important targets of quantum simulation in lattice quantum chromodynamics (QCD).
Direct simulation requires deep quantum circuits to prepare incoming wave packets and follow their collision in real time.
We formulate the HAL QCD method as a quantum-classical hybrid algorithm for scattering problems.
The algorithm avoids such deep circuits by measuring static amplitudes on a quantum computer.
A classical computer uses these amplitudes to calculate an effective interaction and scattering phase shifts.
For a system encoded in $N$ qubits, we estimate that the algorithm requires $O(N)$ circuit executions with $O(N^2)$ gates per circuit.
\end{abstract}

\maketitle

\section{Introduction}

One of the ultimate goals of lattice quantum chromodynamics (QCD) is to understand nuclear physics from first principles of the strong interaction.
Supercomputer simulations of lattice QCD have made significant progress in understanding few-nucleon systems and their interactions \cite{Aoki:2007zf,*Beane:2008ia,*Ishii:2009lzz,*Hatsuda:2010ggg,*Doi:2012ab,*Walker-Loud:2014iea,*Yamazaki:2015nka,*Savage:2016egr,*Davoudi:2017ddj,*Horz:2022glt,*Romero-Lopez:2022usb,*Hanlon:2024fjd}.
Simulations of many-nucleon systems, however, remain challenging because of the exponential degradation of the signal-to-noise ratio with increasing nucleon number \cite{Lepage:1989hd}.
Quantum simulation can potentially achieve an exponential speedup with respect to the nucleon number \cite{Yamamoto:2022jnn}.
Quantum computers may provide a new avenue for connecting lattice QCD with nuclear physics in the future.

Scattering problems are of fundamental importance in nuclear physics.
A typical workflow for the quantum simulation of a scattering process is as follows \cite{Jordan:2012xnu,*Jordan:2011ci}.
To prepare an initial state of two wave packets, free wave packets are placed at spatially separated points, and then the interaction is adiabatically switched on.
Backward evolution operators are repeatedly applied during adiabatic evolution to suppress the propagation of the wave packets.
After that, the wave packets are evolved in real time, and finally measured to extract scattering probabilities.
Scattering phase shifts can also be extracted \cite{Gustafson:2021imb,*Parks:2022kdb,*Turro:2024ksf}.
The entire procedure, including the preparation of interacting wave packets and their subsequent real-time evolution, is computationally demanding.
The resulting deep quantum circuits require quantum devices with high gate fidelity.

\begin{figure}[b]
    \centering
    \includegraphics[width=0.9\linewidth]{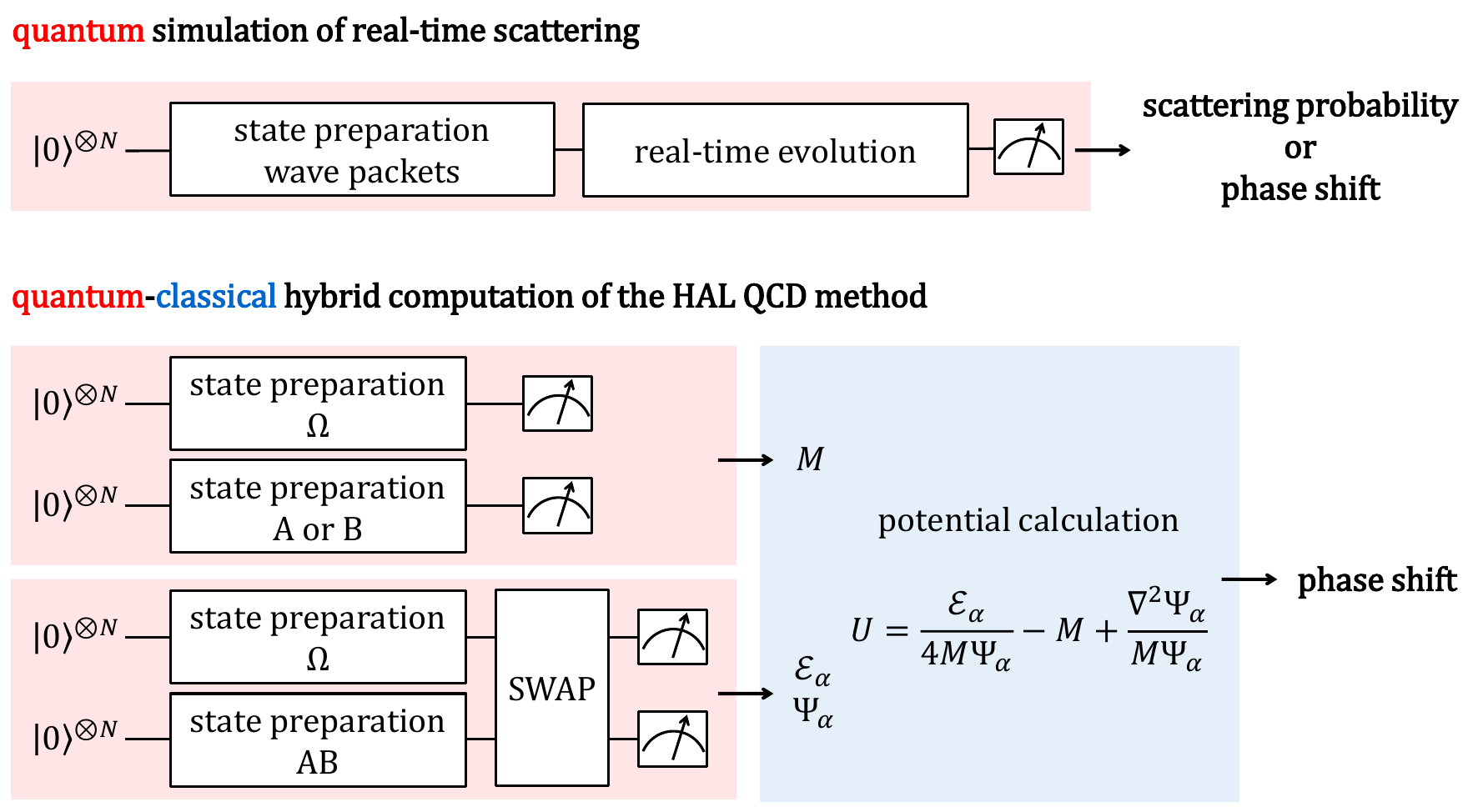}
    \caption{\label{fighybrid}
    Schematic workflows of the quantum simulation of real-time scattering (upper) and the quantum-classical hybrid computation of the HAL QCD method (lower).
    In the state preparation circuits, ``$\Omega$'' denotes a background state, ``A or B'' denotes a one-particle state, and ``AB'' denotes a two-particle state.}
\end{figure}

An alternative approach, the HAL QCD method \cite{Ishii:2006ec}, is to extract scattering information from static amplitudes.
Since this approach is free from the sign problem of real-time simulation, it has been developed in the path integral formalism of lattice QCD \cite{Aoki:2020bew}.
It is also applicable to the Hamiltonian formalism.
As schematically illustrated in Fig.~\ref{fighybrid}, the Hamiltonian formalism of the HAL QCD method can be naturally implemented as a quantum-classical hybrid computation.
The workflow is divided into the quantum computation of expectation values and the classical computation of differential equations.
Compared with quantum simulations of real-time scattering, this hybrid approach requires shallower quantum circuits.
Instead of performing real-time evolution on a quantum computer, we combine and process the data obtained from individual quantum circuits on a classical computer.
Compared with classical simulations of the HAL QCD method, this hybrid approach is expected to achieve exponentially better scaling of the computational cost with respect to the nucleon number.
The classical simulations have been successfully applied to systems of up to three nucleons \cite{Doi:2011gq}.
Since quantum advantage is expected for systems with a larger number of nucleons, physically important applications would be the scattering of large nuclei in vacuum and the scattering of nucleons in dense nuclear matter. 

In this paper, we present a quantum-classical hybrid implementation of the HAL QCD method. 
A related approach for extracting scattering observables is the L\"{u}scher method \cite{Luscher:1990ux}.
This approach has been applied to quantum simulations of scalar field theories \cite{Hardy:2024ric}.
A quantum computer is used to determine low-lying energy levels in a finite volume, from which scattering matrix elements are extracted through the finite-volume quantization condition.
Tensor renormalization group calculations have also been used for the L\"{u}scher and HAL QCD methods \cite{Az-zahra:2026tpn}.
The paper is organized as follows.
We introduce the Hamiltonian formalism of the HAL QCD method in Sec.~\ref{secM}, demonstrate it in a toy model in Sec.~\ref{secEX}, and discuss concrete quantum algorithms in Sec.~\ref{secAL}. 
Finally, Sec.~\ref{secO} is devoted to future prospects.

\section{Method}
\label{secM}

We formulate the HAL QCD method in the Hamiltonian formalism.
For simplicity, we consider elastic scattering of two particles $A$ and $B$ with the same mass.
For a general Hamiltonian $H$, we define the energy offset
\begin{equation}
    E_\Omega = \langle \Omega|H|\Omega\rangle ,
\end{equation}
where $|\Omega\rangle$ is the ground state of a background, such as vacuum and nuclear matter.
The particle mass is given by
\begin{equation}
    M = \langle A|H|A\rangle - E_\Omega  = \langle B|H|B\rangle - E_\Omega ,
\label{eqM}
\end{equation}
where $|A\rangle$ and $|B\rangle$ are the ground states in the presence of $A$ and $B$, respectively.

Let $|k,AB\rangle$ denote the $k$-th energy eigenstate of a two-particle system $AB$ ($k=0,1,\cdots$).
The eigenstate defines the two-particle energy
\begin{equation}
\label{eqEk}
    E_k = \langle k,AB|H|k,AB\rangle - E_\Omega
\end{equation}
and the Nambu–Bethe–Salpeter (NBS) wave function
\begin{equation}
\label{eqNBS}
    \Psi_k({\bm x}) = \langle \Omega| A({\bm x}) B(0) |k,AB\rangle .
\end{equation}
The energy level $k$ is restricted to elastic scattering states below the inelastic threshold $\Lambda$, i.e., $E_k < \Lambda$.
With these definitions, the Schr\"{o}dinger-type equation in the center-of-mass frame
\begin{equation}
\label{eqNLME}
    \frac{E_k^2-4M^2}{4M} \Psi_k ({\bm x}) =  - \frac{\nabla^2}{M} \Psi_k ({\bm x}) + \int d{\bm x}' U({\bm x},{\bm x}') \Psi_k ({\bm x}')
\end{equation}
defines the non-local potential $U({\bm x},{\bm x}')$.
The left-hand side follows from a dispersion relation $E_k=2\sqrt{{\bm p}_k^2+M^2}$.
The non-locality can be treated by a derivative expansion
\begin{equation}
    U({\bm x},{\bm x}') = U({\bm x})\delta({{\bm x}-{\bm x}'}) + O(\nabla) .
\end{equation}
The local potential $U({\bm x})$ must be labeled by $k$ when the derivative expansion is truncated at a finite order.
Adopting the leading order approximation, we obtain the master equation for the local potential
\begin{equation}
\label{eqME}
   U_k({\bm x}) = \frac{E_k^2-4M^2}{4M} + \frac{\nabla^2 \Psi_k({\bm x})}{M \Psi_k({\bm x})}.
\end{equation}
At leading order, a single eigenstate is sufficient to determine the potential, and the ground state $k=0$ is usually used.
This formulation can be generalized to an arbitrary state as long as it does not contain inelastic states.
We define a superposition of eigenstates 
\begin{equation}
    |\alpha,AB\rangle = \sum_{E_k<\Lambda} \alpha_k |k,AB\rangle ,
\end{equation}
where $\alpha$ labels a set of coefficients $\{\alpha_k\}$.
The NBS wave function
\begin{equation}
    \Psi_\alpha({\bm x}) = \langle \Omega| A({\bm x}) B(0) |\alpha,AB\rangle
\end{equation}
and the amplitude
\begin{equation}
\begin{split}
    \mathcal{E}_\alpha({\bm x}) &= \langle \Omega| [[A({\bm x}) B(0), H],H]|\alpha,AB\rangle
    \\
    &=\langle\Omega|A({\bm x})B(0)(H-E_\Omega)^2|\alpha,AB\rangle
\end{split}
\end{equation}
satisfy the full order equation
\begin{equation}
\frac{\mathcal E_\alpha({\bm x})-4M^2\Psi_\alpha({\bm x})}{4M}
= -\frac{\nabla^2}{M}\Psi_\alpha({\bm x}) + \int d{\bm x}'U({\bm x},{\bm x}')\Psi_\alpha({\bm x}').
\end{equation}
At leading order in the derivative expansion, the local potential is given by
\begin{equation}
\label{eqGME}
    U_\alpha({\bm x}) = \frac{\mathcal{E}_\alpha({\bm x})}{4M\Psi_\alpha ({\bm x})} - M + \frac{\nabla^2 \Psi_\alpha ({\bm x})}{M \Psi_\alpha ({\bm x})}  .
\end{equation}
Although the full-order non-local potential $U({\bm x},{\bm x}')$ is independent of $k$ and $\alpha$, the leading-order local potentials \eqref{eqME} and \eqref{eqGME} depend on $k$ and $\alpha$, respectively.
The validity of the leading order approximation is not guaranteed a priori and must be checked a posteriori, for example, by comparing the potentials obtained from different states.

Once the potential is obtained in a finite volume, we construct the infinite-volume potential $U_\infty({\bm x})$ by numerical fitting, and then solve the infinite-volume Schr\"odinger equation
\begin{equation}
\label{eqinfinite}
    \frac{{\bm p}^2}{M} \Psi_\infty({\bm x})=
    \left(-\frac{\nabla^2}{M}+U_\infty({\bm x})\right) \Psi_\infty({\bm x}) .
\end{equation}
The scattering phase shift $\delta$ is extracted from the asymptotic behavior of $\Psi_\infty({\bm x})$.
For example, the asymptotic form is $\Psi_\infty(x) \propto \cos(p|x|+\delta)$ for even-parity scattering in one dimension.

In this paper, we restrict our analysis to elastic scattering for simplicity.
More generally, the HAL QCD method can describe inelastic scattering in a coupled-channel framework by explicitly including all channels open in the energy range of interest \cite{Aoki:2012bb}.
In either case, contributions from omitted channels above the threshold must be suppressed.
In the path integral formalism, the HAL QCD method is formulated in terms of the unequal-time correlation function and imaginary-time evolution exponentially suppresses unwanted contributions \cite{Ishii:2012ssm}.
In the Hamiltonian formalism, however, real-time evolution provides no such suppression.
We need quantum algorithms to suppress unwanted contributions, as discussed in Sec.~\ref{secAL}.

\section{Example}
\label{secEX}

For an explicit demonstration, we consider a simple toy model of protons and neutrons on a one-dimensional periodic lattice.
The free Hamiltonian of protons ($i=p$) and neutrons ($i=n$) is
\begin{equation}
H_i = m\sum_{x} \rho_i(x) -\frac{1}{2m} \sum_{x} c_i^\dagger(x) \hat{\nabla}^2 c_i(x)
\end{equation}
with
\begin{align}
\rho_i(x) &= c_i^\dagger(x) c_i(x)
\\
\hat{\nabla}^2 c_i(x) &= \frac{1}{a^2} \{ c_i(x+a)+c_i(x-a)-2c_i(x) \} .
\end{align}
The total Hamiltonian consists of the free Hamiltonian and an attractive contact interaction
\begin{equation}
\label{eqH}
    H = \sum_{i=p,n} H_i - \lambda \sum_{x} \rho_p(x) \rho_n(x) .
\end{equation}
The proton and neutron numbers $N_i = \sum_x \langle \rho_i(x) \rangle$ are individually conserved.
The vacuum is defined by $N_p=N_n=0$ and its energy is zero, $E_\Omega=0$.
The lattice spacing $a$ is fixed and the continuum limit is not taken here.

We start with the two-body problem $N_p=N_n=1$.
The attractive interaction binds a proton and a neutron into a deuteron.
In the infinite volume, there are a bound state solution $\psi_\infty(x) \sim \exp(-\kappa |x|)$ with the energy
\begin{equation}
\label{eqdeuteron}
\varepsilon = 2m + \frac{2}{m a^2} \left\{ 1-\sqrt{\cos^2\frac{Pa}{2}+\left(\frac{m\lambda a^2}{2}\right)^2} \right\}
\end{equation}
and a scattering solution $\psi_\infty(x) \sim \exp(ipx)$ with the energy
\begin{equation}
\epsilon = 2m+ \frac{2}{ma^2} \left\{ 1-\cos\frac{Pa}{2}\cos(pa) \right\}
\end{equation}
with the total momentum $P$ and the relative momentum $p$.
In a finite periodic volume, the scattering energy forms a discrete spectrum $\epsilon_k$.
In the center-of-mass frame $P=0$, the quantized solution is nothing but the $k$-th NBS wave function 
\begin{equation}
\psi_k(x) = \langle \Omega| c_n(0)c_p(x) |k,pn\rangle
\end{equation}
and satisfies the Schr\"{o}dinger equation
\begin{equation}
\epsilon_k \psi_k(x) = \left\{ 2m - \frac{\hat{\nabla}^2}{m} + u_k(x) \right\} \psi_k(x) .
\end{equation}
This is the non-relativistic limit of Eq.~\eqref{eqME} and thus gives the local potential
\begin{equation}
u_k(x) = -\lambda\delta_{x,0}
\end{equation}
as expected.
The result holds for all $k$ because the leading order approximation is exact for the contact interaction.

\begin{figure}[ht]
    \includegraphics[width=0.48\textwidth]{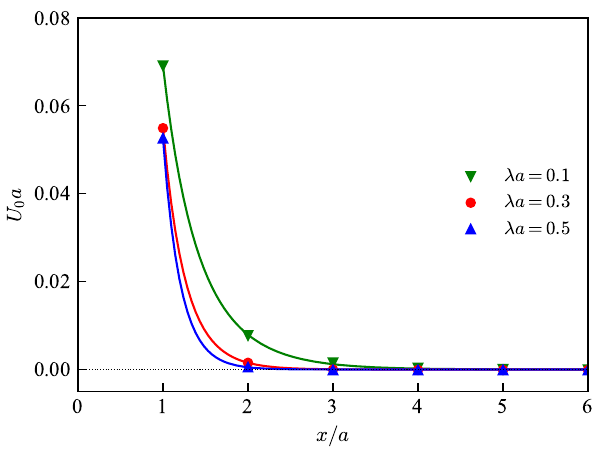}
    \caption{\label{figpotential}
    Leading order potential $U_0(x)$ of the deuteron-deuteron scattering at $ma=10$ and $L=50$.
    The solid curves show fitting results~\eqref{eqfit}.}
\end{figure}

We next consider deuteron-deuteron scattering in the four-body system $N_p=N_n=2$.
Although we know that the exact asymptotic dispersion relation is $2\varepsilon$, we do not use it but a non-relativistic dispersion relation, following the standard prescription of the HAL QCD method.
The mass of a single deuteron is given by the bound state energy $\varepsilon$ with $P=0$,
\begin{equation}
    M=2m + \frac{2}{m a^2} \left\{ 1-\sqrt{1+\left(\frac{m\lambda a^2}{2}\right)^2} \right\} .
\end{equation}
The ground state energy
\begin{equation}
E_0 = \langle 0,dd|H|0,dd\rangle
\end{equation}
and the corresponding NBS wave function
\begin{equation}
\Psi_0(x) = \langle \Omega|c_n(x)c_p(x)c_n(0)c_p(0)|0,dd\rangle
\end{equation}
can be computed by numerical diagonalization for a small system.
The NBS wave function is real because the Hamiltonian is a real symmetric matrix.
Inserting $M$, $E_0$, and $\Psi_0(x)$ into the non-relativistic limit of Eq.~\eqref{eqME} gives the potential
\begin{equation}
U_0(x)=E_0-2M + \frac{\hat{\nabla}^{\,2}\Psi_0(x)}{M\Psi_0(x)} .
\end{equation}
Figure \ref{figpotential} shows the numerical results with the lattice size $L=50$.
Since the potential is divergent at $x=0$ because of the Pauli exclusion principle, we assumed a functional form
\begin{equation}
\label{eqfit}
    U_\infty(x) = \frac{A e^{-Bx}}{x} ,
\end{equation}
where $A$ and $B$ are fitting parameters determined from the data.

\begin{figure}[ht]
    \includegraphics[width=0.48\textwidth]{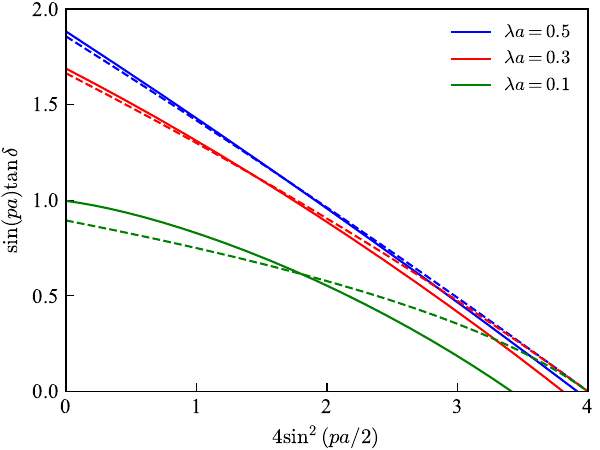}
    \caption{\label{figphaseshift}
    Phase shift $\delta$ of the deuteron-deuteron scattering at $ma=10$.
    The solid curves are the leading order results of the HAL QCD method and the broken curves are the exact results \eqref{eqexact}.}
\end{figure}

Using the resulting potential and the lattice dispersion relation, we solved the infinite-volume Schr\"{o}dinger equation
\begin{equation}
    \frac{4\sin^2 \left(\frac{pa}{2}\right)}{Ma^2} \Psi_\infty(x)=
    \left(-\frac{\hat{\nabla}^2}{M}+U_\infty(x)\right) \Psi_\infty(x)
\end{equation}
to extract the phase shift $\delta$.
Figure~\ref{figphaseshift} shows $\sin(pa)\tan\delta$ as a function of $4\sin^2(pa/2)$, which corresponds to a lattice version of the one-dimensional effective range expansion $p\tan \delta = \frac1{a_s} - \frac12 r_{\rm eff} p^2+O(p^4)$ with the scattering length $a_s$ and effective range $r_{\rm eff}$.
In this toy model, the phase shift can be analytically calculated with the Bethe ansatz \cite{Deguchi_2000},
\begin{equation}
\label{eqexact}
\sin(pa)\tan\delta = 
\frac{m\lambda a^2 \cos^2\left(\frac{pa}{2}\right) }{\sqrt{ \cos^2\left(\frac{pa}{2}\right) + \left(\frac{m\lambda a^2}{2}\right)^2} }.
\end{equation}
The leading order calculation reproduces the qualitative behavior of this exact formula.
The leading order approximation becomes more accurate as the coupling constant $\lambda$ increases.
Strong attraction makes deuterons point-like and suppresses the non-locality of deuteron-deuteron interaction.

\section{Algorithm}
\label{secAL}

We discuss concrete algorithmic implementations for the workflow in Fig.~\ref{fighybrid}.
The computational cost of the classical part is negligible and the quantum part dominates the total cost.
We evaluate the asymptotic scaling of the computational cost under the following assumptions:
\begin{itemize}
    \item We define the computational cost by the gate count of quantum circuits as a function of the qubit number $N$.
    \item The number of physical qubits is proportional to the physical system size $V=(La)^d$.
    \item The lattice spacing $a$ is fixed.
    \item The Hamiltonian is local and thus has $O(V)$ terms.
    \item The fermion encoding is local and thus $O(1)$ \cite{Havlicek:2017vcq}.
    \item We neglect the dependence on algorithmic error tolerances and statistical errors.
\end{itemize}

We need to compute the energy offset $E_\Omega$ and the one-particle mass $M$.
A physically interesting case is that the background $|\Omega\rangle$ is gapped and the one-particle states $|A\rangle$ and $|B\rangle$ are bound states and thus gapped in the center-of-mass frame.
Gapped ground states can be prepared by quantum adiabatic evolution \cite{Albash:2016zte}.
The convergence of adiabatic evolution depends on the energy gap $\Delta$ between the ground state and the first excited state along the evolution.
The number of Trotter steps is given by $T \propto ||H-H_0||/\Delta^2$, where $||H-H_0||$ is the norm of the difference between the physical Hamiltonian and the initial Hamiltonian.
Assuming an appropriate initial Hamiltonian and adiabatic path, we expect $\Delta=O(1)$ for a gapped Hamiltonian and thus $T=O(V)$ for a fixed Trotter time step.
Since the gate count of each evolution operator is $O(V)$, the total gate count scales as $N_{\rm gate}=T \times O(V)=O(N^2)$, which is subleading as shown below.

We also need to compute $\{E_k,\Psi_k({\bm x})\}$ in Eq.~\eqref{eqME} or $\{\mathcal{E}_\alpha({\bm x}),\Psi_\alpha({\bm x})\}$ in Eq.~\eqref{eqGME}.
The off-diagonal amplitudes can be measured by the following SWAP tests.
Provided that circuits to prepare $|\Omega\rangle$ and $|k,AB\rangle$ are constructed, $|\Omega\rangle \otimes |k,AB\rangle$ can be prepared in parallel on two quantum registers.
The NBS wave function $\Psi_k({\bm x})$ can be obtained by 
\begin{equation}
\label{eqSWAP1}
\begin{split}
&\langle\Omega|\otimes\langle k,AB| A({\bm x})B(0) \otimes B^\dagger(0)A^\dagger({\bm n})\mathrm{SWAP} |\Omega\rangle \otimes |k,AB\rangle
\\
&= \langle\Omega|A({\bm x})B(0)|k,AB\rangle
\langle k,AB|B^\dagger(0)A^\dagger({\bm n})|\Omega\rangle
\\
&= \Psi_k({\bm x})\Psi_k^*({\bm n}) ,
\end{split}
\end{equation}
where ${\bm n}$ is a reference point for a normalization $\Psi_k({\bm n})=1$.
Similarly, the amplitude $\mathcal{E}_\alpha({\bm x})$ can be computed as
\begin{equation}
\begin{split}
&\langle\Omega|\otimes\langle\alpha,AB|
[[A({\bm x})B(0),H],H] \otimes B^\dagger(0)A^\dagger({\bm n})
\mathrm{SWAP} |\Omega\rangle \otimes |\alpha,AB\rangle
\\
&=
\langle\Omega|[[A({\bm x})B(0),H],H]|\alpha,AB\rangle
\langle\alpha,AB|B^\dagger(0)A^\dagger({\bm n})|\Omega\rangle
\\
&=
\mathcal{E}_\alpha({\bm x})\Psi_\alpha^*({\bm n}) .
\end{split}
\end{equation}
Expanding non-unitary operators in Pauli strings, we decompose the measured operators into linear combinations of unitary operators and measure their real and imaginary parts by Hadamard tests.
The costs of these SWAP tests are $O(N)$ and therefore subleading.

To use Eq.~\eqref{eqME} with the ground state $k=0$, we construct a circuit to prepare the ground state $|0,AB\rangle$ and to compute its energy $E_0$.
Once the circuit is constructed, we can also compute the NBS wave function $\Psi_0({\bm x})$ by measuring Eq.~\eqref{eqSWAP1}.
A problem is that the scattering energy spectrum is continuous and gapless in infinite space.
In a finite box, the gap is estimated as $\Delta \propto \min (p^2/M) = O(L^{-2})$ and the number of Trotter steps is $T=O(VL^4)$.
Since the gate count of each circuit is $N_{\rm gate}=T\times O(V)$ and $O(V)$ circuits are executed for different $\bm x$, the total computational cost is
\begin{equation}
    N_{\rm gate} \times O(V) = O\left(N^{3+\frac{4}{d}}\right).
\end{equation}

To avoid this $O(L^4)$ overhead associated with the gapless energy spectrum, we should use Eq.~\eqref{eqGME} and a superposition of elastic states $|\alpha,AB\rangle$.
We define a filtering operator $F$ such that
\begin{equation}
F|k,AB\rangle =
\begin{cases}
|k,AB\rangle & (E_k<\Lambda),\\
0 & (E_k\ge\Lambda).
\end{cases}
\end{equation}
If the cutoff parameter $\Lambda$ is below the inelastic threshold, the filtered state $|\alpha,AB\rangle$ is a superposition of elastic states for any initial state.
Energy filtering can be implemented by several algorithms, such as quantum phase estimation (QPE) and quantum eigenvalue transformation of unitary matrices (QETU) \cite{Sakuma:2025kpo}.
The QPE encodes the energy eigenvalues $E_k$ into auxiliary qubits and preserves the coherence of $|\alpha,AB\rangle$ without measuring individual energy eigenvalues.
We can filter out inelastic states by postselecting $E_k<\Lambda-\delta\Lambda$.
With $b$ auxiliary qubits in the energy register, the energy resolution is $\delta\Lambda\propto (E_{\max}-E_{\min})/2^b$, where $E_{\max}-E_{\min}$ is the spectral width of the Hamiltonian.
The number of controlled evolution operators scales as $O(2^b)=O((E_{\max}-E_{\min})/\delta\Lambda)$.
Unlike the ground state preparation, energy filtering does not need to resolve the energy gaps between elastic states, and the energy resolution can be taken as $\delta\Lambda=O(1)$.
Since the spectral width scales as $E_{\max}-E_{\min}=O(V)$ and the cost of each evolution operator is $O(V)$, the gate count scales as $N_{\rm gate}=O(V^2)$.
The same scaling is obtained with QETU although we do not present the details here.
To obtain $\mathcal{E}_\alpha({\bm x})$ and $\Psi_\alpha({\bm x})$ for all $\bm x$, the total computational cost is
\begin{equation}
    N_{\rm gate} \times O(V) = O\left(N^3\right).
\end{equation}
We assume that the initial state has a sufficiently large overlap with the elastic subspace for the postselection probability to be independent of $N$.

\section{Outlook}
\label{secO}

We have formulated the HAL QCD method as a quantum-classical hybrid algorithm for scattering problems.
We leave algorithmic demonstration and circuit construction for future work.
A first step toward a practical implementation would be to carry out simplified simulations with low depth and small width.
By employing approximate state preparation with variational circuits, we could test the method even on currently available devices.
The toy model in Sec.~\ref{secEX} provides a useful test bed for such computational experiments. 
The exact solution allows us to quantitatively assess theoretical approximations, practical implementations, hardware errors, etc.
A long-term goal is to apply the method to nuclear many-body systems, where we expect quantum advantage over conventional lattice QCD simulations on supercomputers.

\begin{acknowledgments}
The author is deeply grateful to Takumi Doi for fruitful discussions and insightful comments.
This work was supported by the RIKEN TRIP initiative (RIKEN Quantum) and JSPS KAKENHI Grant No.~JP25K07295.
\end{acknowledgments}

\bibliography{paper}

\begin{thebibliography}{31}%
\makeatletter
\providecommand \@ifxundefined [1]{%
 \@ifx{#1\undefined}
}%
\providecommand \@ifnum [1]{%
 \ifnum #1\expandafter \@firstoftwo
 \else \expandafter \@secondoftwo
 \fi
}%
\providecommand \@ifx [1]{%
 \ifx #1\expandafter \@firstoftwo
 \else \expandafter \@secondoftwo
 \fi
}%
\providecommand \natexlab [1]{#1}%
\providecommand \enquote  [1]{``#1''}%
\providecommand \bibnamefont  [1]{#1}%
\providecommand \bibfnamefont [1]{#1}%
\providecommand \citenamefont [1]{#1}%
\providecommand \href@noop [0]{\@secondoftwo}%
\providecommand \href [0]{\begingroup \@sanitize@url \@href}%
\providecommand \@href[1]{\@@startlink{#1}\@@href}%
\providecommand \@@href[1]{\endgroup#1\@@endlink}%
\providecommand \@sanitize@url [0]{\catcode `\\12\catcode `\$12\catcode `\&12\catcode `\#12\catcode `\^12\catcode `\_12\catcode `\%12\relax}%
\providecommand \@@startlink[1]{}%
\providecommand \@@endlink[0]{}%
\providecommand \url  [0]{\begingroup\@sanitize@url \@url }%
\providecommand \@url [1]{\endgroup\@href {#1}{\urlprefix }}%
\providecommand \urlprefix  [0]{URL }%
\providecommand \Eprint [0]{\href }%
\providecommand \doibase [0]{https://doi.org/}%
\providecommand \selectlanguage [0]{\@gobble}%
\providecommand \bibinfo  [0]{\@secondoftwo}%
\providecommand \bibfield  [0]{\@secondoftwo}%
\providecommand \translation [1]{[#1]}%
\providecommand \BibitemOpen [0]{}%
\providecommand \bibitemStop [0]{}%
\providecommand \bibitemNoStop [0]{.\EOS\space}%
\providecommand \EOS [0]{\spacefactor3000\relax}%
\providecommand \BibitemShut  [1]{\csname bibitem#1\endcsname}%
\let\auto@bib@innerbib\@empty
\bibitem [{\citenamefont {Aoki}(2007)}]{Aoki:2007zf}%
  \BibitemOpen
  \bibfield  {author} {\bibinfo {author} {\bibfnamefont {S.}~\bibnamefont {Aoki}},\ }\bibfield  {title} {\bibinfo {title} {{Hadron interactions from lattice QCD}},\ }\href {https://doi.org/10.22323/1.042.0002} {\bibfield  {journal} {\bibinfo  {journal} {PoS}\ }\textbf {\bibinfo {volume} {LATTICE2007}},\ \bibinfo {pages} {002} (\bibinfo {year} {2007})},\ \Eprint {https://arxiv.org/abs/0711.2151} {arXiv:0711.2151 [hep-lat]} \BibitemShut {NoStop}%
\bibitem [{\citenamefont {Beane}(2008)}]{Beane:2008ia}%
  \BibitemOpen
  \bibfield  {author} {\bibinfo {author} {\bibfnamefont {S.~R.}\ \bibnamefont {Beane}},\ }\bibfield  {title} {\bibinfo {title} {{Hadronic interactions and nuclear physics}},\ }\href {https://doi.org/10.22323/1.066.0008} {\bibfield  {journal} {\bibinfo  {journal} {PoS}\ }\textbf {\bibinfo {volume} {LATTICE2008}},\ \bibinfo {pages} {008} (\bibinfo {year} {2008})},\ \Eprint {https://arxiv.org/abs/0812.1236} {arXiv:0812.1236 [hep-lat]} \BibitemShut {NoStop}%
\bibitem [{\citenamefont {Ishii}(2009)}]{Ishii:2009lzz}%
  \BibitemOpen
  \bibfield  {author} {\bibinfo {author} {\bibfnamefont {N.}~\bibnamefont {Ishii}} (\bibinfo {collaboration} {PACS-CS, HAL-QCD}),\ }\bibfield  {title} {\bibinfo {title} {{Lattice study of nuclear forces}},\ }\href {https://doi.org/10.22323/1.091.0019} {\bibfield  {journal} {\bibinfo  {journal} {PoS}\ }\textbf {\bibinfo {volume} {LAT2009}},\ \bibinfo {pages} {019} (\bibinfo {year} {2009})},\ \Eprint {https://arxiv.org/abs/1004.0405} {arXiv:1004.0405 [hep-lat]} \BibitemShut {NoStop}%
\bibitem [{\citenamefont {Hatsuda}(2010)}]{Hatsuda:2010ggg}%
  \BibitemOpen
  \bibfield  {author} {\bibinfo {author} {\bibfnamefont {T.}~\bibnamefont {Hatsuda}},\ }\bibfield  {title} {\bibinfo {title} {{Nuclear physics on the lattice}},\ }\href {https://doi.org/10.22323/1.105.0008} {\bibfield  {journal} {\bibinfo  {journal} {PoS}\ }\textbf {\bibinfo {volume} {Lattice2010}},\ \bibinfo {pages} {008} (\bibinfo {year} {2010})}\BibitemShut {NoStop}%
\bibitem [{\citenamefont {Doi}(2012)}]{Doi:2012ab}%
  \BibitemOpen
  \bibfield  {author} {\bibinfo {author} {\bibfnamefont {T.}~\bibnamefont {Doi}} (\bibinfo {collaboration} {HAL QCD}),\ }\bibfield  {title} {\bibinfo {title} {{Nuclear physics from lattice simulations}},\ }\href {https://doi.org/10.22323/1.164.0009} {\bibfield  {journal} {\bibinfo  {journal} {PoS}\ }\textbf {\bibinfo {volume} {LATTICE2012}},\ \bibinfo {pages} {009} (\bibinfo {year} {2012})},\ \Eprint {https://arxiv.org/abs/1212.1572} {arXiv:1212.1572 [hep-lat]} \BibitemShut {NoStop}%
\bibitem [{\citenamefont {Walker-Loud}(2014)}]{Walker-Loud:2014iea}%
  \BibitemOpen
  \bibfield  {author} {\bibinfo {author} {\bibfnamefont {A.}~\bibnamefont {Walker-Loud}},\ }\bibfield  {title} {\bibinfo {title} {{Nuclear Physics Review}},\ }\href {https://doi.org/10.22323/1.187.0013} {\bibfield  {journal} {\bibinfo  {journal} {PoS}\ }\textbf {\bibinfo {volume} {LATTICE2013}},\ \bibinfo {pages} {013} (\bibinfo {year} {2014})},\ \Eprint {https://arxiv.org/abs/1401.8259} {arXiv:1401.8259 [hep-lat]} \BibitemShut {NoStop}%
\bibitem [{\citenamefont {Yamazaki}(2015)}]{Yamazaki:2015nka}%
  \BibitemOpen
  \bibfield  {author} {\bibinfo {author} {\bibfnamefont {T.}~\bibnamefont {Yamazaki}},\ }\bibfield  {title} {\bibinfo {title} {{Hadronic Interactions}},\ }\href {https://doi.org/10.22323/1.214.0009} {\bibfield  {journal} {\bibinfo  {journal} {PoS}\ }\textbf {\bibinfo {volume} {LATTICE2014}},\ \bibinfo {pages} {009} (\bibinfo {year} {2015})},\ \Eprint {https://arxiv.org/abs/1503.08671} {arXiv:1503.08671 [hep-lat]} \BibitemShut {NoStop}%
\bibitem [{\citenamefont {Savage}(2016)}]{Savage:2016egr}%
  \BibitemOpen
  \bibfield  {author} {\bibinfo {author} {\bibfnamefont {M.~J.}\ \bibnamefont {Savage}},\ }\bibfield  {title} {\bibinfo {title} {{Nuclear Physics}},\ }\href {https://doi.org/10.22323/1.256.0021} {\bibfield  {journal} {\bibinfo  {journal} {PoS}\ }\textbf {\bibinfo {volume} {LATTICE2016}},\ \bibinfo {pages} {021} (\bibinfo {year} {2016})},\ \Eprint {https://arxiv.org/abs/1611.02078} {arXiv:1611.02078 [hep-lat]} \BibitemShut {NoStop}%
\bibitem [{\citenamefont {Davoudi}(2018)}]{Davoudi:2017ddj}%
  \BibitemOpen
  \bibfield  {author} {\bibinfo {author} {\bibfnamefont {Z.}~\bibnamefont {Davoudi}},\ }\bibfield  {title} {\bibinfo {title} {{Lattice QCD input for nuclear structure and reactions}},\ }\href {https://doi.org/10.1051/epjconf/201817501022} {\bibfield  {journal} {\bibinfo  {journal} {EPJ Web Conf.}\ }\textbf {\bibinfo {volume} {175}},\ \bibinfo {pages} {01022} (\bibinfo {year} {2018})},\ \Eprint {https://arxiv.org/abs/1711.02020} {arXiv:1711.02020 [hep-lat]} \BibitemShut {NoStop}%
\bibitem [{\citenamefont {H{\"o}rz}(2022)}]{Horz:2022glt}%
  \BibitemOpen
  \bibfield  {author} {\bibinfo {author} {\bibfnamefont {B.}~\bibnamefont {H{\"o}rz}},\ }\bibfield  {title} {\bibinfo {title} {{Spectroscopy and Hadron Interactions}},\ }\href {https://doi.org/10.22323/1.396.0006} {\bibfield  {journal} {\bibinfo  {journal} {PoS}\ }\textbf {\bibinfo {volume} {LATTICE2021}},\ \bibinfo {pages} {006} (\bibinfo {year} {2022})}\BibitemShut {NoStop}%
\bibitem [{\citenamefont {Romero-L{\'o}pez}(2023)}]{Romero-Lopez:2022usb}%
  \BibitemOpen
  \bibfield  {author} {\bibinfo {author} {\bibfnamefont {F.}~\bibnamefont {Romero-L{\'o}pez}},\ }\bibfield  {title} {\bibinfo {title} {{Multi-hadron interactions from lattice QCD}},\ }\href {https://doi.org/10.22323/1.430.0235} {\bibfield  {journal} {\bibinfo  {journal} {PoS}\ }\textbf {\bibinfo {volume} {LATTICE2022}},\ \bibinfo {pages} {235} (\bibinfo {year} {2023})},\ \Eprint {https://arxiv.org/abs/2212.13793} {arXiv:2212.13793 [hep-lat]} \BibitemShut {NoStop}%
\bibitem [{\citenamefont {Hanlon}(2024)}]{Hanlon:2024fjd}%
  \BibitemOpen
  \bibfield  {author} {\bibinfo {author} {\bibfnamefont {A.~D.}\ \bibnamefont {Hanlon}},\ }\bibfield  {title} {\bibinfo {title} {{Hadron spectroscopy and few-body dynamics from Lattice QCD}},\ }\href {https://doi.org/10.22323/1.453.0106} {\bibfield  {journal} {\bibinfo  {journal} {PoS}\ }\textbf {\bibinfo {volume} {LATTICE2023}},\ \bibinfo {pages} {106} (\bibinfo {year} {2024})},\ \Eprint {https://arxiv.org/abs/2402.05185} {arXiv:2402.05185 [hep-lat]} \BibitemShut {NoStop}%
\bibitem [{\citenamefont {Lepage}(1990)}]{Lepage:1989hd}%
  \BibitemOpen
  \bibfield  {author} {\bibinfo {author} {\bibfnamefont {G.~P.}\ \bibnamefont {Lepage}},\ }\bibfield  {title} {\bibinfo {title} {The analysis of algorithms for lattice field theory},\ }in\ \href@noop {} {\emph {\bibinfo {booktitle} {From Actions to Answers: Proceedings of the 1989 Theoretical Advanced Study Institute in Elementary Particle Physics}}},\ \bibinfo {editor} {edited by\ \bibinfo {editor} {\bibfnamefont {T.~A.}\ \bibnamefont {DeGrand}}\ and\ \bibinfo {editor} {\bibfnamefont {D.}~\bibnamefont {Toussaint}}}\ (\bibinfo  {publisher} {World Scientific},\ \bibinfo {address} {Singapore},\ \bibinfo {year} {1990})\ pp.\ \bibinfo {pages} {97--120}\BibitemShut {NoStop}%
\bibitem [{\citenamefont {Yamamoto}\ and\ \citenamefont {Doi}(2024)}]{Yamamoto:2022jnn}%
  \BibitemOpen
  \bibfield  {author} {\bibinfo {author} {\bibfnamefont {A.}~\bibnamefont {Yamamoto}}\ and\ \bibinfo {author} {\bibfnamefont {T.}~\bibnamefont {Doi}},\ }\bibfield  {title} {\bibinfo {title} {{Toward Nuclear Physics from Lattice QCD on Quantum Computers}},\ }\href {https://doi.org/10.1093/ptep/ptae019} {\bibfield  {journal} {\bibinfo  {journal} {PTEP}\ }\textbf {\bibinfo {volume} {2024}},\ \bibinfo {pages} {033D02} (\bibinfo {year} {2024})},\ \Eprint {https://arxiv.org/abs/2211.14550} {arXiv:2211.14550 [hep-lat]} \BibitemShut {NoStop}%
\bibitem [{\citenamefont {Jordan}\ \emph {et~al.}(2012)\citenamefont {Jordan}, \citenamefont {Lee},\ and\ \citenamefont {Preskill}}]{Jordan:2012xnu}%
  \BibitemOpen
  \bibfield  {author} {\bibinfo {author} {\bibfnamefont {S.~P.}\ \bibnamefont {Jordan}}, \bibinfo {author} {\bibfnamefont {K.~S.~M.}\ \bibnamefont {Lee}},\ and\ \bibinfo {author} {\bibfnamefont {J.}~\bibnamefont {Preskill}},\ }\bibfield  {title} {\bibinfo {title} {{Quantum Algorithms for Quantum Field Theories}},\ }\href {https://doi.org/10.1126/science.1217069} {\bibfield  {journal} {\bibinfo  {journal} {Science}\ }\textbf {\bibinfo {volume} {336}},\ \bibinfo {pages} {1130} (\bibinfo {year} {2012})},\ \Eprint {https://arxiv.org/abs/1111.3633} {arXiv:1111.3633 [quant-ph]} \BibitemShut {NoStop}%
\bibitem [{\citenamefont {Jordan}\ \emph {et~al.}(2014)\citenamefont {Jordan}, \citenamefont {Lee},\ and\ \citenamefont {Preskill}}]{Jordan:2011ci}%
  \BibitemOpen
  \bibfield  {author} {\bibinfo {author} {\bibfnamefont {S.~P.}\ \bibnamefont {Jordan}}, \bibinfo {author} {\bibfnamefont {K.~S.~M.}\ \bibnamefont {Lee}},\ and\ \bibinfo {author} {\bibfnamefont {J.}~\bibnamefont {Preskill}},\ }\bibfield  {title} {\bibinfo {title} {{Quantum Computation of Scattering in Scalar Quantum Field Theories}},\ }\href@noop {} {\bibfield  {journal} {\bibinfo  {journal} {Quant. Inf. Comput.}\ }\textbf {\bibinfo {volume} {14}},\ \bibinfo {pages} {1014} (\bibinfo {year} {2014})},\ \Eprint {https://arxiv.org/abs/1112.4833} {arXiv:1112.4833 [hep-th]} \BibitemShut {NoStop}%
\bibitem [{\citenamefont {Gustafson}\ \emph {et~al.}(2021)\citenamefont {Gustafson}, \citenamefont {Zhu}, \citenamefont {Dreher}, \citenamefont {Linke},\ and\ \citenamefont {Meurice}}]{Gustafson:2021imb}%
  \BibitemOpen
  \bibfield  {author} {\bibinfo {author} {\bibfnamefont {E.}~\bibnamefont {Gustafson}}, \bibinfo {author} {\bibfnamefont {Y.}~\bibnamefont {Zhu}}, \bibinfo {author} {\bibfnamefont {P.}~\bibnamefont {Dreher}}, \bibinfo {author} {\bibfnamefont {N.~M.}\ \bibnamefont {Linke}},\ and\ \bibinfo {author} {\bibfnamefont {Y.}~\bibnamefont {Meurice}},\ }\bibfield  {title} {\bibinfo {title} {{Real-time quantum calculations of phase shifts using wave packet time delays}},\ }\href {https://doi.org/10.1103/PhysRevD.104.054507} {\bibfield  {journal} {\bibinfo  {journal} {Phys. Rev. D}\ }\textbf {\bibinfo {volume} {104}},\ \bibinfo {pages} {054507} (\bibinfo {year} {2021})},\ \Eprint {https://arxiv.org/abs/2103.06848} {arXiv:2103.06848 [hep-lat]} \BibitemShut {NoStop}%
\bibitem [{\citenamefont {Parks}\ \emph {et~al.}(2024)\citenamefont {Parks}, \citenamefont {Carignan-Dugas}, \citenamefont {Gustafson}, \citenamefont {Meurice},\ and\ \citenamefont {Dreher}}]{Parks:2022kdb}%
  \BibitemOpen
  \bibfield  {author} {\bibinfo {author} {\bibfnamefont {Z.}~\bibnamefont {Parks}}, \bibinfo {author} {\bibfnamefont {A.}~\bibnamefont {Carignan-Dugas}}, \bibinfo {author} {\bibfnamefont {E.}~\bibnamefont {Gustafson}}, \bibinfo {author} {\bibfnamefont {Y.}~\bibnamefont {Meurice}},\ and\ \bibinfo {author} {\bibfnamefont {P.}~\bibnamefont {Dreher}},\ }\bibfield  {title} {\bibinfo {title} {{Applying the noiseless extrapolation error mitigation protocol to calculate real-time quantum field theory scattering phase shifts}},\ }\href {https://doi.org/10.1103/PhysRevD.109.014505} {\bibfield  {journal} {\bibinfo  {journal} {Phys. Rev. D}\ }\textbf {\bibinfo {volume} {109}},\ \bibinfo {pages} {014505} (\bibinfo {year} {2024})},\ \Eprint {https://arxiv.org/abs/2212.05333} {arXiv:2212.05333 [quant-ph]} \BibitemShut {NoStop}%
\bibitem [{\citenamefont {Turro}\ \emph {et~al.}(2024)\citenamefont {Turro}, \citenamefont {Wendt}, \citenamefont {Quaglioni}, \citenamefont {Pederiva},\ and\ \citenamefont {Roggero}}]{Turro:2024ksf}%
  \BibitemOpen
  \bibfield  {author} {\bibinfo {author} {\bibfnamefont {F.}~\bibnamefont {Turro}}, \bibinfo {author} {\bibfnamefont {K.~A.}\ \bibnamefont {Wendt}}, \bibinfo {author} {\bibfnamefont {S.}~\bibnamefont {Quaglioni}}, \bibinfo {author} {\bibfnamefont {F.}~\bibnamefont {Pederiva}},\ and\ \bibinfo {author} {\bibfnamefont {A.}~\bibnamefont {Roggero}},\ }\bibfield  {title} {\bibinfo {title} {{Evaluation of phase shifts for nonrelativistic elastic scattering using quantum computers}},\ }\href {https://doi.org/10.1103/PhysRevC.110.054604} {\bibfield  {journal} {\bibinfo  {journal} {Phys. Rev. C}\ }\textbf {\bibinfo {volume} {110}},\ \bibinfo {pages} {054604} (\bibinfo {year} {2024})},\ \Eprint {https://arxiv.org/abs/2407.04155} {arXiv:2407.04155 [quant-ph]} \BibitemShut {NoStop}%
\bibitem [{\citenamefont {Ishii}\ \emph {et~al.}(2007)\citenamefont {Ishii}, \citenamefont {Aoki},\ and\ \citenamefont {Hatsuda}}]{Ishii:2006ec}%
  \BibitemOpen
  \bibfield  {author} {\bibinfo {author} {\bibfnamefont {N.}~\bibnamefont {Ishii}}, \bibinfo {author} {\bibfnamefont {S.}~\bibnamefont {Aoki}},\ and\ \bibinfo {author} {\bibfnamefont {T.}~\bibnamefont {Hatsuda}},\ }\bibfield  {title} {\bibinfo {title} {{The Nuclear Force from Lattice QCD}},\ }\href {https://doi.org/10.1103/PhysRevLett.99.022001} {\bibfield  {journal} {\bibinfo  {journal} {Phys. Rev. Lett.}\ }\textbf {\bibinfo {volume} {99}},\ \bibinfo {pages} {022001} (\bibinfo {year} {2007})},\ \Eprint {https://arxiv.org/abs/nucl-th/0611096} {arXiv:nucl-th/0611096} \BibitemShut {NoStop}%
\bibitem [{\citenamefont {Aoki}\ and\ \citenamefont {Doi}(2020)}]{Aoki:2020bew}%
  \BibitemOpen
  \bibfield  {author} {\bibinfo {author} {\bibfnamefont {S.}~\bibnamefont {Aoki}}\ and\ \bibinfo {author} {\bibfnamefont {T.}~\bibnamefont {Doi}},\ }\bibfield  {title} {\bibinfo {title} {{Lattice QCD and baryon-baryon interactions: HAL QCD method}},\ }\href {https://doi.org/10.3389/fphy.2020.00307} {\bibfield  {journal} {\bibinfo  {journal} {Front. in Phys.}\ }\textbf {\bibinfo {volume} {8}},\ \bibinfo {pages} {307} (\bibinfo {year} {2020})},\ \Eprint {https://arxiv.org/abs/2003.10730} {arXiv:2003.10730 [hep-lat]} \BibitemShut {NoStop}%
\bibitem [{\citenamefont {Doi}\ \emph {et~al.}(2012)\citenamefont {Doi}, \citenamefont {Aoki}, \citenamefont {Hatsuda}, \citenamefont {Ikeda}, \citenamefont {Inoue}, \citenamefont {Ishii}, \citenamefont {Murano}, \citenamefont {Nemura},\ and\ \citenamefont {Sasaki}}]{Doi:2011gq}%
  \BibitemOpen
  \bibfield  {author} {\bibinfo {author} {\bibfnamefont {T.}~\bibnamefont {Doi}}, \bibinfo {author} {\bibfnamefont {S.}~\bibnamefont {Aoki}}, \bibinfo {author} {\bibfnamefont {T.}~\bibnamefont {Hatsuda}}, \bibinfo {author} {\bibfnamefont {Y.}~\bibnamefont {Ikeda}}, \bibinfo {author} {\bibfnamefont {T.}~\bibnamefont {Inoue}}, \bibinfo {author} {\bibfnamefont {N.}~\bibnamefont {Ishii}}, \bibinfo {author} {\bibfnamefont {K.}~\bibnamefont {Murano}}, \bibinfo {author} {\bibfnamefont {H.}~\bibnamefont {Nemura}},\ and\ \bibinfo {author} {\bibfnamefont {K.}~\bibnamefont {Sasaki}} (\bibinfo {collaboration} {HAL QCD}),\ }\bibfield  {title} {\bibinfo {title} {{Exploring Three-Nucleon Forces in Lattice QCD}},\ }\href {https://doi.org/10.1143/PTP.127.723} {\bibfield  {journal} {\bibinfo  {journal} {Prog. Theor. Phys.}\ }\textbf {\bibinfo {volume} {127}},\ \bibinfo {pages} {723} (\bibinfo {year} {2012})},\ \Eprint {https://arxiv.org/abs/1106.2276} {arXiv:1106.2276 [hep-lat]} \BibitemShut {NoStop}%
\bibitem [{\citenamefont {Luscher}(1991)}]{Luscher:1990ux}%
  \BibitemOpen
  \bibfield  {author} {\bibinfo {author} {\bibfnamefont {M.}~\bibnamefont {Luscher}},\ }\bibfield  {title} {\bibinfo {title} {{Two particle states on a torus and their relation to the scattering matrix}},\ }\href {https://doi.org/10.1016/0550-3213(91)90366-6} {\bibfield  {journal} {\bibinfo  {journal} {Nucl. Phys. B}\ }\textbf {\bibinfo {volume} {354}},\ \bibinfo {pages} {531} (\bibinfo {year} {1991})}\BibitemShut {NoStop}%
\bibitem [{\citenamefont {Hardy}\ \emph {et~al.}(2026)\citenamefont {Hardy} \emph {et~al.}}]{Hardy:2024ric}%
  \BibitemOpen
  \bibfield  {author} {\bibinfo {author} {\bibfnamefont {A.}~\bibnamefont {Hardy}} \emph {et~al.},\ }\bibfield  {title} {\bibinfo {title} {{Scattering Processes from Quantum Simulation Algorithms for Scalar Field Theories}},\ }\href {https://doi.org/10.1103/3krb-wwfx} {\bibfield  {journal} {\bibinfo  {journal} {PRX Quantum}\ }\textbf {\bibinfo {volume} {7}},\ \bibinfo {pages} {010343} (\bibinfo {year} {2026})},\ \Eprint {https://arxiv.org/abs/2407.13819} {arXiv:2407.13819 [quant-ph]} \BibitemShut {NoStop}%
\bibitem [{\citenamefont {Az-zahra}\ \emph {et~al.}(2026)\citenamefont {Az-zahra}, \citenamefont {Takeda},\ and\ \citenamefont {Yamazaki}}]{Az-zahra:2026tpn}%
  \BibitemOpen
  \bibfield  {author} {\bibinfo {author} {\bibfnamefont {F.~I.}\ \bibnamefont {Az-zahra}}, \bibinfo {author} {\bibfnamefont {S.}~\bibnamefont {Takeda}},\ and\ \bibinfo {author} {\bibfnamefont {T.}~\bibnamefont {Yamazaki}},\ }\bibfield  {title} {\bibinfo {title} {{Multiparticle states investigation with the tensor renormalization group method}},\ }\href {https://doi.org/10.1103/zhq7-swns} {\bibfield  {journal} {\bibinfo  {journal} {Phys. Rev. D}\ }\textbf {\bibinfo {volume} {114}},\ \bibinfo {pages} {074501} (\bibinfo {year} {2026})},\ \Eprint {https://arxiv.org/abs/2606.22321} {arXiv:2606.22321 [hep-lat]} \BibitemShut {NoStop}%
\bibitem [{\citenamefont {Aoki}\ \emph {et~al.}(2013)\citenamefont {Aoki}, \citenamefont {Charron}, \citenamefont {Doi}, \citenamefont {Hatsuda}, \citenamefont {Inoue},\ and\ \citenamefont {Ishii}}]{Aoki:2012bb}%
  \BibitemOpen
  \bibfield  {author} {\bibinfo {author} {\bibfnamefont {S.}~\bibnamefont {Aoki}}, \bibinfo {author} {\bibfnamefont {B.}~\bibnamefont {Charron}}, \bibinfo {author} {\bibfnamefont {T.}~\bibnamefont {Doi}}, \bibinfo {author} {\bibfnamefont {T.}~\bibnamefont {Hatsuda}}, \bibinfo {author} {\bibfnamefont {T.}~\bibnamefont {Inoue}},\ and\ \bibinfo {author} {\bibfnamefont {N.}~\bibnamefont {Ishii}},\ }\bibfield  {title} {\bibinfo {title} {{Construction of energy-independent potentials above inelastic thresholds in quantum field theories}},\ }\href {https://doi.org/10.1103/PhysRevD.87.034512} {\bibfield  {journal} {\bibinfo  {journal} {Phys. Rev. D}\ }\textbf {\bibinfo {volume} {87}},\ \bibinfo {pages} {034512} (\bibinfo {year} {2013})},\ \Eprint {https://arxiv.org/abs/1212.4896} {arXiv:1212.4896 [hep-lat]} \BibitemShut {NoStop}%
\bibitem [{\citenamefont {Ishii}\ \emph {et~al.}(2012)\citenamefont {Ishii}, \citenamefont {Aoki}, \citenamefont {Doi}, \citenamefont {Hatsuda}, \citenamefont {Ikeda}, \citenamefont {Inoue}, \citenamefont {Murano}, \citenamefont {Nemura},\ and\ \citenamefont {Sasaki}}]{Ishii:2012ssm}%
  \BibitemOpen
  \bibfield  {author} {\bibinfo {author} {\bibfnamefont {N.}~\bibnamefont {Ishii}}, \bibinfo {author} {\bibfnamefont {S.}~\bibnamefont {Aoki}}, \bibinfo {author} {\bibfnamefont {T.}~\bibnamefont {Doi}}, \bibinfo {author} {\bibfnamefont {T.}~\bibnamefont {Hatsuda}}, \bibinfo {author} {\bibfnamefont {Y.}~\bibnamefont {Ikeda}}, \bibinfo {author} {\bibfnamefont {T.}~\bibnamefont {Inoue}}, \bibinfo {author} {\bibfnamefont {K.}~\bibnamefont {Murano}}, \bibinfo {author} {\bibfnamefont {H.}~\bibnamefont {Nemura}},\ and\ \bibinfo {author} {\bibfnamefont {K.}~\bibnamefont {Sasaki}} (\bibinfo {collaboration} {HAL QCD}),\ }\bibfield  {title} {\bibinfo {title} {{Hadron{\textendash}hadron interactions from imaginary-time Nambu{\textendash}Bethe{\textendash}Salpeter wave function on the lattice}},\ }\href {https://doi.org/10.1016/j.physletb.2012.04.076} {\bibfield  {journal} {\bibinfo  {journal} {Phys. Lett. B}\ }\textbf {\bibinfo {volume} {712}},\ \bibinfo {pages} {437} (\bibinfo {year} {2012})},\ \Eprint
  {https://arxiv.org/abs/1203.3642} {arXiv:1203.3642 [hep-lat]} \BibitemShut {NoStop}%
\bibitem [{\citenamefont {Deguchi}\ \emph {et~al.}(2000)\citenamefont {Deguchi}, \citenamefont {Essler}, \citenamefont {G{\"o}hmann}, \citenamefont {Kl{\"u}mper}, \citenamefont {Korepin},\ and\ \citenamefont {Kusakabe}}]{Deguchi_2000}%
  \BibitemOpen
  \bibfield  {author} {\bibinfo {author} {\bibfnamefont {T.}~\bibnamefont {Deguchi}}, \bibinfo {author} {\bibfnamefont {F.}~\bibnamefont {Essler}}, \bibinfo {author} {\bibfnamefont {F.}~\bibnamefont {G{\"o}hmann}}, \bibinfo {author} {\bibfnamefont {A.}~\bibnamefont {Kl{\"u}mper}}, \bibinfo {author} {\bibfnamefont {V.}~\bibnamefont {Korepin}},\ and\ \bibinfo {author} {\bibfnamefont {K.}~\bibnamefont {Kusakabe}},\ }\bibfield  {title} {\bibinfo {title} {Thermodynamics and excitations of the one-dimensional hubbard model},\ }\href {https://doi.org/10.1016/s0370-1573(00)00010-7} {\bibfield  {journal} {\bibinfo  {journal} {Physics Reports}\ }\textbf {\bibinfo {volume} {331}},\ \bibinfo {pages} {197} (\bibinfo {year} {2000})}\BibitemShut {NoStop}%
\bibitem [{\citenamefont {Havl{\'\i}{\v{c}}ek}\ \emph {et~al.}(2017)\citenamefont {Havl{\'\i}{\v{c}}ek}, \citenamefont {Troyer},\ and\ \citenamefont {Whitfield}}]{Havlicek:2017vcq}%
  \BibitemOpen
  \bibfield  {author} {\bibinfo {author} {\bibfnamefont {V.}~\bibnamefont {Havl{\'\i}{\v{c}}ek}}, \bibinfo {author} {\bibfnamefont {M.}~\bibnamefont {Troyer}},\ and\ \bibinfo {author} {\bibfnamefont {J.~D.}\ \bibnamefont {Whitfield}},\ }\bibfield  {title} {\bibinfo {title} {{Operator locality in the quantum simulation of fermionic models}},\ }\href {https://doi.org/10.1103/PhysRevA.95.032332} {\bibfield  {journal} {\bibinfo  {journal} {Phys. Rev. A}\ }\textbf {\bibinfo {volume} {95}},\ \bibinfo {pages} {032332} (\bibinfo {year} {2017})},\ \Eprint {https://arxiv.org/abs/1701.07072} {arXiv:1701.07072 [quant-ph]} \BibitemShut {NoStop}%
\bibitem [{\citenamefont {Albash}\ and\ \citenamefont {Lidar}(2018)}]{Albash:2016zte}%
  \BibitemOpen
  \bibfield  {author} {\bibinfo {author} {\bibfnamefont {T.}~\bibnamefont {Albash}}\ and\ \bibinfo {author} {\bibfnamefont {D.~A.}\ \bibnamefont {Lidar}},\ }\bibfield  {title} {\bibinfo {title} {{Adiabatic quantum computation}},\ }\href {https://doi.org/10.1103/RevModPhys.90.015002} {\bibfield  {journal} {\bibinfo  {journal} {Rev. Mod. Phys.}\ }\textbf {\bibinfo {volume} {90}},\ \bibinfo {pages} {015002} (\bibinfo {year} {2018})},\ \Eprint {https://arxiv.org/abs/1611.04471} {arXiv:1611.04471 [quant-ph]} \BibitemShut {NoStop}%
\bibitem [{\citenamefont {Sakuma}\ \emph {et~al.}(2026)\citenamefont {Sakuma}, \citenamefont {Wada}, \citenamefont {Kanno}, \citenamefont {Keithley}, \citenamefont {Sugisaki}, \citenamefont {Abe}, \citenamefont {Nakamura},\ and\ \citenamefont {Yamamoto}}]{Sakuma:2025kpo}%
  \BibitemOpen
  \bibfield  {author} {\bibinfo {author} {\bibfnamefont {R.}~\bibnamefont {Sakuma}}, \bibinfo {author} {\bibfnamefont {K.}~\bibnamefont {Wada}}, \bibinfo {author} {\bibfnamefont {S.}~\bibnamefont {Kanno}}, \bibinfo {author} {\bibfnamefont {K.}~\bibnamefont {Keithley}}, \bibinfo {author} {\bibfnamefont {K.}~\bibnamefont {Sugisaki}}, \bibinfo {author} {\bibfnamefont {T.}~\bibnamefont {Abe}}, \bibinfo {author} {\bibfnamefont {H.}~\bibnamefont {Nakamura}},\ and\ \bibinfo {author} {\bibfnamefont {N.}~\bibnamefont {Yamamoto}},\ }\bibfield  {title} {\bibinfo {title} {{Quantum-phase-estimation-based filtering: Performance analysis and application to low-energy spectral calculations}},\ }\href {https://doi.org/10.1103/m85k-7q32} {\bibfield  {journal} {\bibinfo  {journal} {Phys. Rev. A}\ }\textbf {\bibinfo {volume} {113}},\ \bibinfo {pages} {012602} (\bibinfo {year} {2026})},\ \Eprint {https://arxiv.org/abs/2507.01361} {arXiv:2507.01361 [quant-ph]} \BibitemShut {NoStop}%
\end{thebibliography}%

\end{document}